\RequirePackage[T1]{fontenc}
\documentclass[10pt,journal,compsoc]{IEEEtran}

\usepackage{amsmath,amssymb,amsthm}
\usepackage{booktabs,array,multirow}
\usepackage{graphicx}
\usepackage[table]{xcolor}
\usepackage{url}
\usepackage{microtype}
\ifdefined\XeTeXversion
  \catcode"2014=13\relax
  \protected\def—{\textemdash}
\fi
\usepackage[hidelinks]{hyperref}
\hypersetup{pdfauthor={Wenxuan Xiao, Xu Cao, and Chengcheng Li}}
\usepackage{algorithm}
\usepackage{algpseudocode}
\usepackage{listings}
\usepackage{enumitem}
\setlist{nosep, leftmargin=1.35em}
\ifCLASSOPTIONcompsoc
  \usepackage[nocompress]{cite}
\else
  \usepackage{cite}
\fi

\newcommand{\sys}{\textsc{TriviumDB}}
\newcommand{\tql}{\textsc{TQL}}
\newcommand{\quiver}{\textsc{QuIVer}}
\newcommand{\nodeid}{\texttt{NodeId}}

\newcommand{\missing}{\textemdash}

\makeatletter

\newsavebox{\tdbTableBox}
\def\tdbLayoutIssues{}
\newenvironment{tdbcheckedtable}[1]{%
  \def\tdbTableName{#1}%
  \begin{lrbox}{\tdbTableBox}%
}{%
  \end{lrbox}%
  \ifdim\wd\tdbTableBox>\linewidth
    \xdef\tdbLayoutIssues{\tdbLayoutIssues\space Table~\tdbTableName=\the\wd\tdbTableBox\space(limit~\the\linewidth);}%
  \fi
  \usebox{\tdbTableBox}%
}
\AtEndDocument{%
  \ifx\tdbLayoutIssues\@empty\else
    \PackageWarning{TriviumTKDE}{Layout width exceeded: \tdbLayoutIssues}%
  \fi
}
\makeatother

\newtheorem{definition}{Definition}
\newtheorem{invariant}{Invariant}
\graphicspath{{figures/}}

\newcommand{\pairApiVecEightRate}{30,863}

\newcommand{\pairApiVecEightQual}{95.00}
\newcommand{\pairApiVecEightK}{30.9}

\newcommand{\pairApiBroadOneTail}{0.575}
\newcommand{\pairApiBroadOneQual}{93.47}

\newcommand{\pairApiPipeOneRate}{1,289}

\newcommand{\pairApiPipeEightRate}{3,012}

\newcommand{\pairApiPipeEightQual}{93.43}

\newcommand{\pairTqlNarrowOneTail}{7.916}

\newcommand{\pairTqlBroadOneTail}{318.06}
\newcommand{\pairTqlBroadOneQual}{100.00}

\newcommand{\pairTqlGraphOneTail}{1.335}

\newcommand{\pairTqlPipeOneRate}{855}

\newcommand{\pairTqlPipeEightRate}{4,134}

\newcommand{\pairTqlPipeEightQual}{90.67}

\newcommand{\pairPgVecEightRate}{4,628}

\newcommand{\pairPgVecEightQual}{94.87}

\newcommand{\pairPgNarrowOneTail}{3.999}

\newcommand{\pairPgBroadOneTail}{1.557}
\newcommand{\pairPgBroadOneQual}{93.50}

\newcommand{\pairPgGraphOneTail}{2.571}

\newcommand{\pairPgPipeEightRate}{3,525}

\newcommand{\pairPgPipeEightQual}{93.23}

\newcommand{\pairJsonNarrowOneTail}{2.885}

\newcommand{\pairJsonGraphOneTail}{0.736}

\newcommand{\pairDuckVecOneTail}{2.726}

\newcommand{\pairDuckBroadOneTail}{68.343}
\newcommand{\pairDuckBroadOneQual}{100.00}

\newcommand{\pairSqVecOneTail}{149.86}

\newcommand{\pairSqNarrowOneTail}{3.050}

\newcommand{\pairExVecOneTail}{592.78}
\newcommand{\pairExVecOneQual}{100.00}

\newcommand{\pairPgNarrowOneWarmTail}{3.292}
\newcommand{\pairPgGraphOneWarmTail}{0.744}
\newcommand{\pairVecAdv}{6.67}
\newcommand{\pairScale}{4.83}
\newcommand{\pairBuildPg}{29.89}

\begin{document}
\bstctlcite{IEEEexample:BSTcontrol}

\title{\sys{}: Resource-Bounded Embedded Vector, Graph, and Document Storage for Agentic Data Engineering}

\author{Wenxuan~Xiao, Xu~Cao, and Chengcheng~Li%
\IEEEcompsocitemizethanks{%
\IEEEcompsocthanksitem W. Xiao, X. Cao, and C. Li are with Astrmira Tech. (e-mail: w.xiao@astrmira.com, x.cao@astrmira.com, bcc@astrmira.com).}}

\markboth{TriviumDB}%
{Xiao, Cao, and Li: \sys{}: Resource-Bounded Embedded Vector, Graph, and Document Storage for Agentic Data Engineering}

\IEEEtitleabstractindextext{%
\begin{abstract}
Long-running autonomous agents maintain evolving memory across dense embeddings, document attributes, sparse text, and entity-relationship graphs. When an application coordinates separate vector, document, and graph stores, each retrieval stage crosses an API boundary and each store manages its own recovery and memory budget. We present \sys{}, an embedded Rust storage engine that unifies vector, graph, sparse-text, and document storage under a single \nodeid{} identity, a shared write-ahead log, and a 64\,KiB-aligned index container. \sys{} pairs hot \quiver{} SM-L2 routing and optional centered-INT8 SSD reranking with \tql{} pipelines, a bounded Cascades physical planner, atomic file-group checkpoints, and a shared \texttt{ResourceRuntime} that reserves maintenance memory across co-located stores. Evaluated on Cohere-100K (768d) and LongMemEval-S using held-out queries and Linux \texttt{cgroup v2} caps, \sys{} reaches \pairApiVecEightK{}\,kQPS on eight-client vector search ($\pairVecAdv{}\times$ relational PostgreSQL~17+\texttt{pgvector}), achieves zero torn cross-modal states across 120 ext4 \texttt{SIGKILL} trials, sustains $10.58\times$ lower P95 latency than PostgreSQL at 384\,MiB RAM where DuckDB+VSS OOMs, and cuts per-agent private RAM by $6.2\times$ across 50 co-located stores.
\end{abstract}

}

\maketitle
\IEEEdisplaynontitleabstractindextext
\IEEEpeerreviewmaketitle

\section{Introduction}
\label{sec:intro}

\IEEEPARstart{A}{utonomous} language agents can interleave reasoning with tool use~\cite{yao2023react} and retain information across interactions~\cite{wang2024agentsurvey,packer2023memgpt}. A single memory may have a textual account, a vector for semantic retrieval, and links to the evidence that supports or supersedes it~\cite{chhikara2025mem0,rasmussen2025zep,xu2025amem}. Updating a fact can therefore change both the record a query should retrieve and the evidence it should follow.

\begin{figure*}[t]
  \centering
  \includegraphics[width=0.77\textwidth]{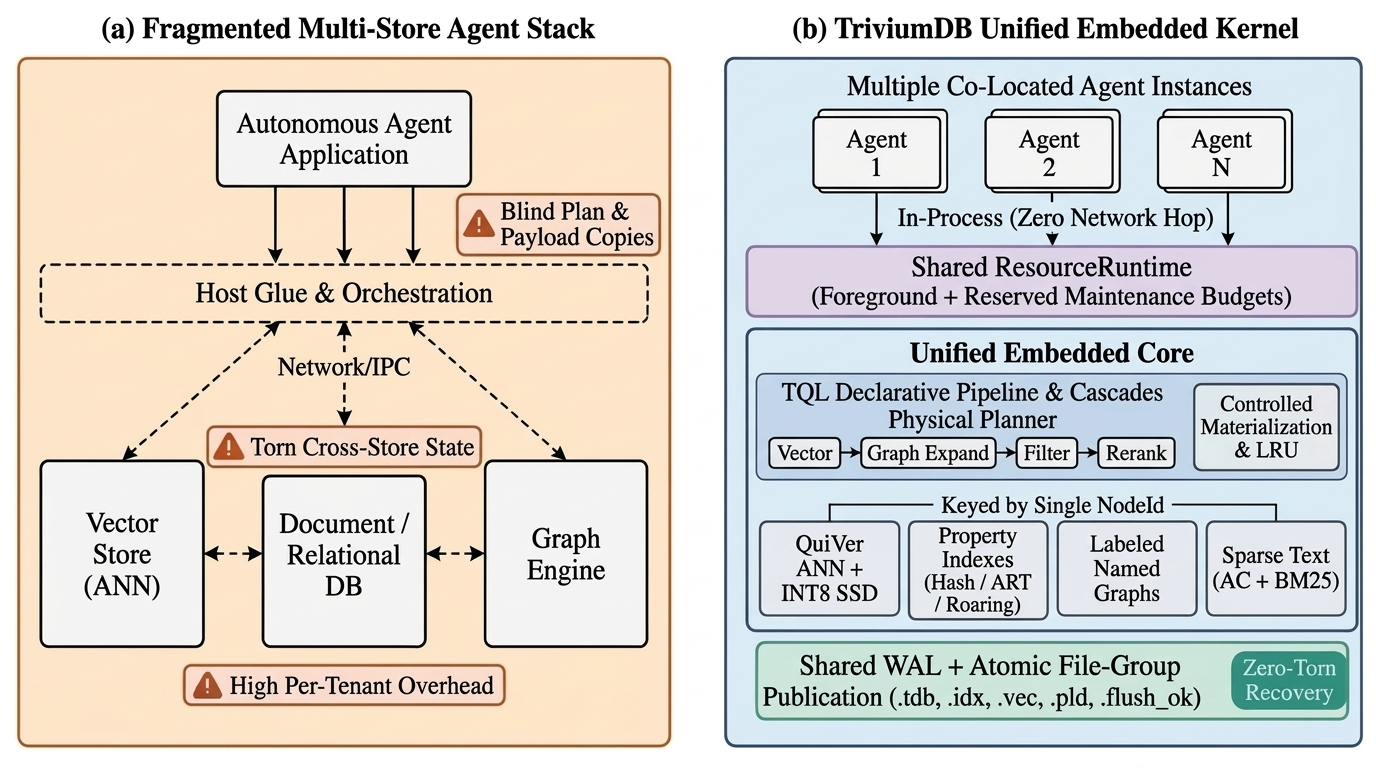}
  \caption{Contrast between (a) a fragmented multi-store agent stack with host glue and torn cross-store failure modes, and (b) the unified embedded \sys{} kernel co-locating vector, graph, document, and sparse-text engines under one \nodeid{}, single WAL, atomic file-group publication, and shared \texttt{ResourceRuntime}.}
  \label{fig:architecture}
\end{figure*}

One implementation composes a vector service, a relational or document store, and a graph engine in application code (Fig.~\ref{fig:architecture}(a)). When those stores commit independently and the application executes each retrieval stage separately, four costs arise:
\begin{enumerate}
  \item \textbf{Cross-store serialization and lock tax.} Routine hybrid queries (semantic recall $\rightarrow$ 1-hop graph expansion $\rightarrow$ active filter $\rightarrow$ rerank) devolve into multiple IPC or API round trips, repeated JSON decoding, and host-side joins that saturate under concurrency.
  \item \textbf{Blind cross-modal planning.} Without shared statistics across modalities, host glue fixes either attribute pre-filtering or vector over-fetching. Across filter selectivities from 0.5\% to 50\%, optimal operator order flips sharply: decoding payloads for 25\% of a 100K store parses tens of megabytes of JSON and degrades P95 latency by nearly two orders of magnitude.
  \item \textbf{Torn cross-store crash recovery.} Interleaved vector, attribute, and graph mutations across uncoordinated stores leave dangling edges or orphaned embeddings after abrupt process termination.
  \item \textbf{Memory pressure across stores.} Each resident index consumes part of the same container budget. Independently sized caches and checkpoint workspaces also compete with foreground queries. We measure the resulting page reads, failed operations, and scheduling delays in Sections~\ref{sec:eval:cgroup} and~\ref{sec:eval:fleet}.
\end{enumerate}

Existing engines already combine several of these operations. PostgreSQL with \texttt{pgvector} integrates vectors into SQL~\cite{kane2024pgvector}, and NaviX supports graph predicates and vector search inside K\`{u}zu~\cite{sehgal2025navix}. Our question is how to execute such pipelines, publish updates atomically, and budget memory for queries and checkpoints when many embedded agent stores share a host.

We present \sys{}, a resource-bounded embedded multimodal storage engine in Rust with Python and Node.js bindings (Fig.~\ref{fig:architecture}(b)). All modalities share a 64-bit \nodeid{}, a single WAL, and a 64\,KiB-aligned index container (\texttt{.idx}) published atomically with cold vectors (\texttt{.vec}) and generation-scoped payloads (\texttt{.pld.<gen>}) via a SHA-256 commit marker (\texttt{.flush\_ok}). Rather than proposing an isolated ANN index, this paper presents the end-to-end systems architecture integrating \quiver{}~\cite{xiao2026quiver}, source-blocked graphs, property/text indexes, declarative \tql{} execution, and multi-tenant lifecycle control, measuring where each mechanism delivers gains and where engineering trade-offs apply.

\noindent\textbf{Contributions.}
\begin{itemize}
  \item \textbf{Hot/cold unified storage (Section~\ref{sec:storage}).} A tightly bound file group consolidating \quiver{} SM-L2 routing, sparse text (AC+BM25), property indexes (Hash/ART/Roaring), graph directories, and centered-INT8/INT4 SSD rerank rows into one 64\,KiB-aligned \texttt{.idx} container with \texttt{madvise}-reclaimable cold vectors.
  \item \textbf{Declarative hybrid pipelines and plan selection (Section~\ref{sec:execution}).} \tql{} and a bounded Cascades optimizer with controlled materialization and workspace admission, analyzing the Property-First vs.\ ANN-First cost trade-off across selectivities and validating post-expansion destination-filter selection under out-degree skew.
  \item \textbf{Atomic lifecycle and multi-instance governance (Section~\ref{sec:lifecycle}).} Unified WAL and atomic file-group checkpoint recovery (Invariant~\ref{inv:zerotorn}), zero-write read-only \texttt{GenerationStore} snapshots, and a shared \texttt{ResourceRuntime} with reserved maintenance headroom and four-phase draining shutdown.
  \item \textbf{End-to-end systems evaluation (Section~\ref{sec:eval}).} Reproducible Cohere-100K and LongMemEval-S evaluations against PostgreSQL~17+\texttt{pgvector}, DuckDB+VSS, and SQLite+\texttt{sqlite-vec} with measured retrieval quality and Linux \texttt{cgroup v2} limits, characterizing concurrent scaling, low-RAM survival, ext4 crash consistency, 50-store R/W isolation across Python and Rust, and temporal/graph memory ranking.
\end{itemize}

\section{Agentic Workloads and Design Principles}
\label{sec:background}

Persistent agent memory supports knowledge updates and retrieval across sessions~\cite{packer2023memgpt,wu2025longmemeval}. Our workload models an update as a vector, text, JSON attributes, and labeled links such as \texttt{SUPERSEDES}. A read may retrieve semantic seeds, follow evidence links, apply predicates, and rerank the survivors. These operations recur in memory and graph retrieval systems~\cite{chhikara2025mem0,rasmussen2025zep,gutierrez2024hipporag}. We study how an embedded engine executes them when many agent stores share a host and when a container limits memory to 256\,MiB--2\,GiB.

\begin{table*}[t]
\centering
\caption{Architectural comparison of storage substrates used for agentic memory and multimodal retrieval.}
\label{tab:arch_compare}
\begin{tdbcheckedtable}{I}
\scriptsize
\setlength{\tabcolsep}{3.0pt}
\begin{tabular}{@{}lllllll@{}}
\toprule
\textbf{System} & \textbf{Deploy} & \textbf{Native Modalities} & \textbf{Consistency scope} & \textbf{Cold Vector / Disk Path} & \textbf{Hybrid Planner} & \textbf{Resource scope} \\
\midrule
PG~17+\texttt{pgvector}~\cite{stonebraker1986postgres,kane2024pgvector} & Server & Rel., JSONB, Vec. & Single-DB ACID & Shared buffers + OS cache & SQL optimizer & Server pool \\
DuckDB+VSS~\cite{raasveldt2019duckdb,duckvss} & Embedded & Rel., JSON, HNSW & DB transactions & In-memory HNSW & Columnar SQL & Buffer manager \\
SQLite+\texttt{sqlite-vec}~\cite{hipp2020sqlite,garcia2024sqlitevec} & Embedded & Rel., JSON, Exact Vec. & Single-DB ACID & BLOB cosine scan & Cost-based SQL & Per-conn cache \\
K\`{u}zu~\cite{feng2023kuzu,sehgal2025navix} & Embedded & Property Graph, Vec. & Single-DB ACID & Disk HNSW (NaviX) & Cypher joins & Per-DB buffer \\
Milvus~\cite{wang2021milvus,milvusconsistency} & Distributed & Vec., Scalar Filter & Configurable reads & Segment indexes & Scalar pushdown & Cluster quota \\
Mem0 / Zep~\cite{chhikara2025mem0,rasmussen2025zep} & App Stack & Vec. + Graph + Doc & Backend-dependent & Backend-dependent & Application logic & Backend-dependent \\
\midrule
\textbf{\sys{}} & \textbf{Embedded} & \textbf{Vec., Graph, Doc, Text} & \textbf{Single WAL+FG} & \textbf{SM-L2 + INT8 SSD/mmap} & \textbf{\tql{}+Cascades} & \textbf{\texttt{ResourceRuntime}} \\
\bottomrule
\end{tabular}
\end{tdbcheckedtable}
\end{table*}

Table~\ref{tab:arch_compare} separates deployment and indexing choices. K\`{u}zu's NaviX brings filtered vector search into the graph engine. The SQLite configuration timed here computes exact cosine distances over a BLOB column. DuckDB's VSS index must fit in RAM~\cite{duckvss}. On our Cohere workload it exhausted the cgroup at 512\,MiB and below. PostgreSQL continued serving queries, with more index pages read as the cap fell (Table~\ref{tab:cgroup_matrix}).

These observations yield four design principles for \sys{}:
\begin{itemize}
  \item \textbf{P1 (Single-identity unity):} Key vector, graph, text, and JSON facts by one \nodeid{} under a single WAL and atomic file-group commit boundary.
  \item \textbf{P2 (Hot routing, reclaimable cold facts):} Keep only compact routing and index metadata in non-reclaimable anonymous RAM; place raw vectors and JSON payloads in cold files with \texttt{madvise} reclamation and optional compressed SSD reranking.
  \item \textbf{P3 (Single-statement pipelines):} Execute vector recall, graph expansion, filtering, and reranking inside one declarative \tql{} plan with controlled materialization and workspace admission.
  \item \textbf{P4 (Multi-instance lifecycle control):} Govern co-located stores under a shared \texttt{ResourceRuntime} with reserved maintenance headroom, zero-write read-only snapshots, and deterministic handle draining.
\end{itemize}

\section{Unified Hot/Cold Multimodal Storage}
\label{sec:storage}

\begin{figure*}[t]
  \centering
  \includegraphics[width=0.77\textwidth]{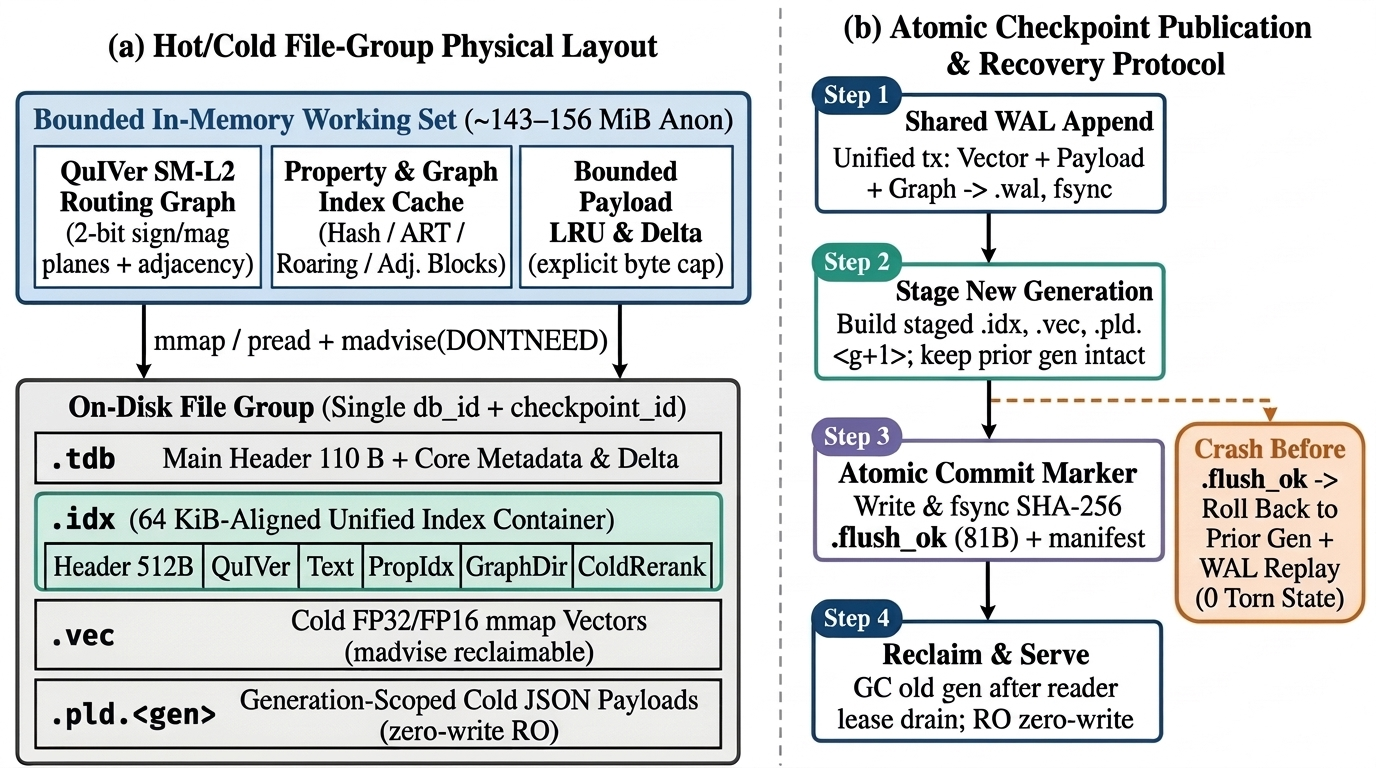}
  \caption{Physical storage and persistence architecture of \sys{}: (a) separation of the bounded anonymous working set from the on-disk file group (\texttt{.tdb}, 64\,KiB-aligned \texttt{.idx} container, \texttt{.vec}, and generation-scoped \texttt{.pld.<gen>}); (b) four-step atomic checkpoint publication and crash-recovery protocol using a shared WAL and SHA-256 \texttt{.flush\_ok} commit marker.}
  \label{fig:storage}
\end{figure*}

This section presents \sys{}'s unified data model, physical file-group layout, hot/cold memory stratification, and \quiver{} vector indexing path (Fig.~\ref{fig:storage}).

\subsection{Unified Multimodal Data Model}
\label{sec:storage:model}

Rather than projecting graphs onto relational join tables or bolting external vector IDs onto document rows, \sys{} models an agent memory store as a single multimodal graph-document-vector database keyed by a dense 64-bit external identifier.

\begin{definition}[Multimodal Memory Store]
\label{def:store}
A \sys{} database instance of dimension $D \in [1, 3072]$ and scalar type $\tau \in \{\texttt{f32}, \texttt{f16}, \texttt{u64}\}$ is a tuple $\mathcal{D} = (\mathcal{V}, \mathcal{G}, \mathcal{T}, \mathcal{I})$, where:
\begin{itemize}
  \item $\mathcal{V}$ maps active node identifiers $u \in \nodeid{}$ to a triple $(\mathbf{x}_u, p_u, \sigma_u)$, comprising a vector $\mathbf{x}_u \in \tau^D$, a semi-structured JSON payload $p_u$, and internal slot/tombstone metadata $\sigma_u$.
  \item $\mathcal{G} = \{G_0, G_1, \dots, G_m\}$ is a collection of labeled directed graphs sharing $\mathcal{V}$, consisting of a default graph $G_0$ and user-defined named graphs $G_i = (V_i, E_i, r_i)$ with member sets $V_i \subseteq \text{dom}(\mathcal{V})$, directed weighted labeled edges $e = (u, v, \ell, w, m_e) \in E_i$, and monotonic structural revision $r_i$.
  \item $\mathcal{T}$ stores registered document text and keyword dictionaries bound to nodes and document-chunk provenance records.
  \item $\mathcal{I}$ maintains secondary indexes over $\mathcal{V}$ and $\mathcal{G}$: \quiver{} Euclidean ANN (or optional Pelorus hyperbolic ANN~\cite{xiao2026pelorus}), sparse text (Aho--Corasick~\cite{aho1975corasick} + BM25~\cite{robertson2009bm25}), and typed property indexes (Hash, Adaptive Radix Tree~\cite{leis2013art}, Roaring bitmaps~\cite{lemire2016roaring}, composite, and N-gram).
\end{itemize}
\end{definition}

Keying all four structures by the same \nodeid{} (mapped internally to compact dense \texttt{u32} slots) eliminates cross-store ID translation tables. Deleting a node cascades atomically to its slot tombstone, vector exclusion, property postings, text postings, and default/named graph memberships within a single transaction.

\subsection{Unified File Group and Aligned \texttt{.idx} Container}
\label{sec:storage:format}

\sys{} consolidates persistent state into a tightly bound file group sharing a 16-byte immutable \texttt{db\_id} and per-checkpoint 16-byte \texttt{checkpoint\_id}:
\begin{itemize}
  \item \textbf{Main file (\texttt{<db>.tdb}).} A 110-byte header carries format metadata, dtype/dimension, \texttt{db\_id}, \texttt{checkpoint\_id}, and extended CRC32, followed by node identities, default/named graph blocks, document archives, edit receipts, and checkpoint state. \texttt{Rom} mode embeds vectors/payloads inline; default \texttt{Mmap} mode stores cold facts externally.
  \item \textbf{Unified index container (\texttt{<db>.idx}).} Consolidates all auxiliary indexes into one container fronted by a 512-byte CRC header (\texttt{TDBINDEX}) and 32-byte directory entries. Every component starts on a \textbf{64\,KiB boundary} matching Windows \texttt{MapViewOfFile} and native Direct I/O alignment, packing \quiver{}, sparse text, property indexes, source-blocked \texttt{GraphDir}, optional \texttt{ColdRerank}, and Pelorus~\cite{xiao2026pelorus} into a single mapped artifact. Open verifies overflow bounds, non-overlap, alignment, identity pairing, and component CRCs.
  \item \textbf{Cold vectors (\texttt{.vec}) and generation payloads (\texttt{.pld.<gen>}).} Full-precision \texttt{f32}/\texttt{f16} vectors live sequentially in \texttt{.vec}; immutable generation-scoped \texttt{.pld.<gen>} files enable zero-copy reader pinning while staging generation $g+1$.
  \item \textbf{Durability controls.} \texttt{.wal} logs unified multimodal transactions; \texttt{.publish} tracks staged checkpoints; \texttt{.flush\_ok} (81\,B) commits Mmap checkpoints with an external-payload SHA-256; and \texttt{.lock} holds cross-process leases.
\end{itemize}

\subsection{Hot/Cold Memory Stratification and \quiver{} SSD Reranking}
\label{sec:storage:quiver}

Memory mapping delegates page replacement to the operating system~\cite{crotty2022mmap}. An HNSW index stores graph links in addition to the vectors~\cite{malkov2020hnsw}; whether those links can be evicted depends on the implementation. \sys{} keeps a \textbf{bounded anonymous working set} for navigation and places cold data in \textbf{reclaimable storage} (Fig.~\ref{fig:storage}(a)):

\noindent\textbf{Training-free SM-L2 navigation.} For \texttt{f32}/\texttt{f16} vectors, \sys{} uses \quiver{}~\cite{xiao2026quiver} once node count exceeds $\text{clamp}(\lceil 666{,}667 / D \rceil, 209, 834)$ (834 nodes for $D=768$). Graph construction uses two-bit binary quantization (BQ) with signature-diversity pruning and an entry-reachable spanning tree (\texttt{u32} parent per node) so incremental mutations never disconnect regions. During search, \quiver{} navigates via training-free \textbf{SM-L2} representation: two compact bit-planes (sign and strong/weak magnitude) plus per-vector scalar metadata (weak amplitude, amplitude delta, and reconstruction norm), requiring $16\lceil D/64\rceil + 20$ bytes per node (212\,bytes/node at $D=768$, or $\approx 21$\,MB for 100K vectors) with zero codebook training or sample calibration. Conceptually, each coordinate reconstructs as $\hat{x}_j = s_j (a_w + b_j \Delta a)$, and SM-L2 evaluates squared Euclidean distance using SIMD popcount and bit-plane arithmetic.

\noindent\textbf{Reclaimable cold vectors and centered-INT8/INT4 SSD reranking.} By default, Top-$K$ scoring reranks a bounded pool (default $\max(K, 64)$) against exact vectors in \texttt{.vec}. After startup CRC verification, \sys{} advises the OS to reclaim clean \texttt{.vec} pages (\texttt{madvise(MADV\_DONTNEED)} on Unix; cold remapping on Windows), keeping anonymous heap for 100K$\times$768d vectors at 143.5\,MiB. When hard RAM caps fall below \texttt{.vec} (307\,MiB at 100K$\times$768d), applications enable \sys{}'s compressed cold reader inside \texttt{.idx}. Vectors are unit-normalized, centered against a generation-fixed FP32 mean sampled from up to 32,768 active rows, and quantized in 128-dimensional groups with per-group FP32 scale/bias, inverse reconstruction norm, and CRC32:
\begin{itemize}
  \item \textbf{\texttt{centered\_int8}} (\texttt{accuracy}): encodes $[-127, 127]$, shrinking a 3,072-byte 768d vector to 824\,B payload (832\,B at 64B alignment; 1,024\,B Direct I/O)—$3.7\times$ smaller with near-exact rerank fidelity.
  \item \textbf{\texttt{centered\_int4}} (\texttt{compact}): packs two 4-bit codes $[0, 15]$ per byte ($\approx 6.8\times$ smaller), but higher quantization variance can widen rerank pools at tight recall targets (Section~\ref{sec:eval:cgroup}).
\end{itemize}
The compressed reader borrows \quiver{}'s SM-L2 routing graph under the core R/W lock (no graph copy) and fetches cold rows via aligned Direct I/O or \texttt{pread} with a byte-capped Ready-row LRU and Pending coalescing.

\noindent\textbf{Property, graph, and payload caches.} Secondary property indexes map field values to compact posting structures: Hash for equality, ART~\cite{leis2013art} for ordered range scans and prefix/order-preserving pagination, and Roaring bitmaps~\cite{lemire2016roaring} for low-cardinality intersections. Business graph edges persist in source-blocked adjacency segments (\texttt{MappedGraphStore} inside \texttt{.idx}) accompanied by incoming-neighbor and edge-label directories. Cold JSON payloads in \texttt{.pld.<gen>} are cached through an explicit byte-bounded LRU; every lookup charges raw JSON byte length and decoded allocation against a query-scoped payload ledger (Section~\ref{sec:execution:mat}).

\section{Declarative Hybrid Query Execution and Planning}
\label{sec:execution}

Co-locating multimodal state inside one file group removes network serialization, yet multi-call host APIs still incur repeated lock acquisition, boundary conversion, and missed optimization across stages. \sys{} addresses this through \tql{} (Trivium Query Language), a bounded Cascades physical optimizer, and budget-governed materialization.

\subsection{\tql{} Composable Multimodal Pipelines}
\label{sec:execution:tql}

\tql{} unifies document filtering (\texttt{FIND}), Cypher-inspired graph patterns (\texttt{MATCH})~\cite{francis2018cypher}, named graphs (\texttt{GRAPH}), dense/hyperbolic vector search (\texttt{SEARCH}), sparse text (\texttt{TEXT}), and document provenance (\texttt{DOCUMENTS}) into single-statement pipelines connected by \texttt{WITH}. Fig.~\ref{fig:tql_q4} shows the exact timed Q4 hybrid query evaluated in Section~\ref{sec:eval}: top-10 vector seed recall, 1-hop \texttt{cites} graph expansion, \texttt{status == "active"} filtering, exact vector reranking, and projection of \texttt{id} and \texttt{summary}.

\begin{figure}[t]
\begin{lstlisting}
SEARCH VECTOR <q> TOP 10 AS seed
WITH seed
EXPAND seed [:cites*1..1] AS rel
WITH rel WHERE rel.status == "active"
RANK rel BY VECTOR <q> TOP 10
RETURN rel.id AS id, rel.summary AS summary
\end{lstlisting}
\caption{Timed single-statement \tql{} hybrid pipeline (Q4): top-10 vector seeds, 1-hop \texttt{cites} expansion, active filter, vector rerank, and \texttt{id}/\texttt{summary} projection.}
\label{fig:tql_q4}
\end{figure}

\tql{} supports prepared statements (\texttt{PreparedTql}) that parse and validate AST structure, column scopes, and parameter slots once, attaching UTF-8 source spans (\texttt{query\_span}) across five diagnostic stages (\texttt{lex}, \texttt{parse}, \texttt{bind}, \texttt{plan}, \texttt{execute}). Crucially, pushing the entire multi-stage workflow into one \tql{} statement acquires a single read snapshot, keeps intermediate candidates as compact \nodeid{} vectors inside Rust, and releases the Python GIL for the entire pipeline duration.

\subsection{Bounded Cascades Physical Optimizer}
\label{sec:execution:cascades}

\sys{} compiles \tql{} queries through a two-tier planner combining an \texttt{AccessPath} selector (\texttt{planner.rs}) and a bounded Cascades memo optimizer (\texttt{cascades.rs})~\cite{graefe1995cascades}. Each query entry and pipeline stage forms a Memo Group whose logical operators (\texttt{SearchSource}, \texttt{Expand}, \texttt{Filter}, \texttt{Rank}, \texttt{TextSearch}, \texttt{Return}) expand into bounded physical alternatives—including \texttt{QuiverVectorSearch}, \texttt{ExactVectorSearch}, \texttt{PropertyHashLookup}, \texttt{PropertyOrderedLookup}, \texttt{PropertyBitmapLookup}, \texttt{PropertyIndexIntersection}, \texttt{GraphExpandSerial}, \texttt{GraphExpandParallel}, \texttt{PayloadFilterScan}, and \texttt{ExactRerankHeap}.

Every physical alternative tracks six physical properties—\texttt{ordering}, \texttt{exactness} (\texttt{Exact} vs.\ \texttt{Approximate}), \texttt{materialization} (\texttt{Streaming} vs.\ \texttt{Materialized}), \texttt{available\_columns}, \texttt{score}, and \texttt{path}—and is scored by a deterministic cost vector aggregating estimated cardinality, temporary memory bytes, and modality-specific page reads (vector, payload, and graph pages). To prevent optimizer latency from dwarfing sub-millisecond embedded queries, Cascades enforces strict group/expression exploration caps and deterministic tie-breaking; exceeding the exploration budget degrades cleanly to a valid fallback plan rather than stalling execution.

\subsection{Cross-Modal Plan-Selection Cost Model}
\label{sec:execution:crossover}

A central trade-off in filtered vector search is choosing between \emph{Property-First} execution (evaluate attribute index $\rightarrow$ verify residual predicates $\rightarrow$ exact vector scoring over survivors) and \emph{ANN-First} execution (navigate \quiver{} SM-L2 with candidate budget $B$ $\rightarrow$ filter candidates $\rightarrow$ exact reranking of qualifying hits)~\cite{wei2020analyticdbv,zhang2023vbase,patel2024acorn}. Let $N$ be corpus size, $s \in (0, 1]$ predicate selectivity, $C_{\text{idx}}(sN)$ the index lookup cost, $c_{\text{pld}}$ per-candidate payload verification cost when a predicate is not index-covered, and $c_{\text{vec}}$ per-candidate exact scoring cost. Property-First incurs
\[
T_{\text{PF}}(s) = C_{\text{idx}}(sN) + sN(c_{\text{pld}} + c_{\text{vec}}),
\]
where the verification and scoring terms are linear in the number of survivors. Under ANN-First, a discrete candidate budget $B(s, R^\star)$ is calibrated from fixed search tiers (\emph{e.g.}, $\{128, 512, 2048, 4096\}$) to meet target recall $R^\star$, yielding
\[
T_{\text{AF}}(s, B) \approx C_{\text{nav}}(B) + B c_{\text{pld}} + \min(B, sB) c_{\text{vec}}.
\]
On Cohere-100K, Property-First had the lower P95 at 1\% selectivity (9.60 vs.\ 19.50\,ms). At 2\%, ANN-First took 10.05\,ms compared with 19.30\,ms for Property-First, with $B=2{,}048$ and $sN=2{,}000$.

\noindent\textbf{Planner scope.} In the evaluated implementation, Cascades applies cost-based operator selection automatically to \emph{post-expansion destination filters} (\texttt{EXPAND ... WHERE}), choosing between \texttt{PayloadFilterScan} and bitmap intersection from frontier cardinality and index statistics. By contrast, the single-clause vector-filter shorthand (\texttt{SEARCH VECTOR ... WHERE}) executes Property-First statically. Section~\ref{sec:eval:plan} compares the two plans through the same Rust entry point across the full selectivity sweep.

\subsection{Controlled Materialization and Workspace Admission}
\label{sec:execution:mat}

Classical column stores delay tuple reconstruction until after selective predicates~\cite{abadi2007materialization}. \sys{} adapts this principle to multimodal agent pipelines as \textbf{controlled materialization}:
\begin{enumerate}
  \item \textbf{ID-only navigation and intersection.} \quiver{} SM-L2 routing operates strictly on compact bit-planes and dense \texttt{u32} slots; multi-predicate \texttt{AND} filters sort indexed equality predicates by posting cardinality and intersect Roaring bitmaps~\cite{lemire2016roaring} before touching payloads; and \texttt{search\_ids} / \texttt{search\_ids\_batch} omit payload reads altogether when callers consume only IDs.
  \item \textbf{Scoped payload ledger and conservative admission.} Whenever a pipeline stage must inspect unindexed JSON fields, recheck composite predicates, or project final \texttt{RETURN} rows, every cold payload read passes through a query-scoped payload ledger. Before copying vectors, adjacency slices, or decoded JSON objects into \texttt{RETURN}, \texttt{GROUP BY}, \texttt{DISTINCT}, or \texttt{ORDER BY} buffers, \tql{} reserves estimated peak workspace bytes against both the instance limit and the shared \texttt{ResourceRuntime}.
  \item \textbf{Fail-fast budget rejection with zero partial mutation.} If workspace reservation exceeds available headroom, execution aborts immediately with a structured \texttt{ResourceBudgetExceeded} error carrying \texttt{(resource, requested, used, limit)} and releases all temporary reservations via RAII guards; for DML statements, admission occurs prior to WAL append, preserving atomicity.
\end{enumerate}

Notably, controlled materialization does \emph{not} imply zero payload decoding prior to final projection: when Property-First rechecks unindexed or residual predicates over $25{,}000$ candidates at $25\%$ selectivity, \sys{} explicitly meters and bounds the resulting 16.4\,MB payload scan, exposing the exact byte cost in query profiles and quantifying the headroom for ANN-First switching at broader selectivities.

\section{Atomic Persistence, Snapshots, and Multi-Instance Lifecycle}
\label{sec:lifecycle}

Agentic platforms rarely run a single static store inside a dedicated host. Instead, they co-locate dozens of mutable stores inside memory-capped containers, checkpoint continuously, take point-in-time snapshots for rollback or debugging, and terminate workers unpredictably. This section details \sys{}'s crash-consistent publication protocol, zero-write read-only snapshots, and shared \texttt{ResourceRuntime}.

\subsection{Unified WAL and Atomic File-Group Publication}
\label{sec:lifecycle:atomic}

In a fragmented stack, inserting a memory node requires updating a vector engine, a document database, and a graph engine independently; crashing mid-sequence leaves torn cross-modal state. \sys{} eliminates this failure class by binding all mutations to a single WAL and publishing checkpoints as atomic file groups (Fig.~\ref{fig:storage}(b)).

\noindent\textbf{Single-WAL transaction commit.} Write-ahead logging orders log persistence before data-page updates~\cite{mohan1992aries}. In \sys{}, direct CRUD, batch inserts, and explicit \texttt{TxBuilder} transactions validate dimensions, uniqueness, and workspace admission before appending one atomic frame to \texttt{.wal} carrying vector, payload, graph, and receipt mutations under a shared checkpoint seal. In-memory application occurs only after WAL durability (\texttt{fsync} or strongest mode in \texttt{group\_commit()}); post-WAL apply failures engage recovery protection.

\noindent\textbf{Four-step checkpoint publication.} Compaction or \texttt{flush()} publishes generation $g+1$ without mutating generation $g$ in place:
\begin{enumerate}
  \item \textbf{WAL capture:} Sync pending WAL frames and record generation-$g$ files in \texttt{.publish}.
  \item \textbf{Staged build:} Stream-write candidate \texttt{.tdb}, 64\,KiB-aligned \texttt{.idx}, \texttt{.vec}, and \texttt{.pld.<g+1>} with incremental CRCs and SHA-256 digests, leaving generation $g$ intact.
  \item \textbf{Atomic commit marker:} \texttt{fsync} staged files, swap container/main pointers, write-and-\texttt{fsync} the 81-byte \texttt{.flush\_ok} commit marker (carrying \texttt{checkpoint\_id} and external-payload SHA-256), and sync the parent directory.
  \item \textbf{Reclamation:} Swap in a synced empty WAL bound to the new seal and GC generation~$g$ once reader leases drain.
\end{enumerate}

\begin{invariant}[Zero-Torn Cross-Modal Publication]
\label{inv:zerotorn}
Under fail-stop process crashes with durable filesystem syncs, any crash before \texttt{.flush\_ok} is published in Step~3 rolls back to the intact prior generation $g$ via \texttt{.publish} and replays \texttt{.wal}; any crash after Step~3 validates the complete generation-$g+1$ container and components before cleaning staging remnants. Thus vector, payload, property-index, and graph state always reflect an identical prefix of committed transactions.
\end{invariant}

\subsection{Zero-Write Read-Only and \texttt{GenerationStore}}
\label{sec:lifecycle:snapshots}

Parallel evaluators and readers often inspect historical agent memory without risking unintended mutations. \sys{} enforces \textbf{physical zero-write} semantics in \texttt{ReadOnly} and \texttt{Immutable} modes: opening, querying, and closing never modify database artifacts or WAL files and fail structurally on missing or mismatched containers.

For point-in-time archival and cross-worker migration, \texttt{create\_snapshot}, \texttt{verify\_snapshot}, \texttt{restore\_snapshot}, and \texttt{GenerationStore} checkpoint pending WAL state, stream-copy the full file group (including \texttt{.idx} and SSD rerank segments) into a hidden staging directory, write a manifest recording each file's size, CRC32, and SHA-256 digest, and publish via exclusive rename plus directory \texttt{fsync}. \texttt{verify\_snapshot} rejects symlinks, stray WAL/temp files, or digest mismatches; readers hold shared generation leases so concurrent GC never unlinks mapped files on Unix or triggers Windows sharing violations.

\subsection{Shared \texttt{ResourceRuntime} and Deterministic Shutdown}
\label{sec:lifecycle:runtime}

When an application mounts $M$ embedded agent stores inside one process, uncoordinated per-store thread pools and caches cause thread oversubscription and memory overshoot~\cite{dong2021rocksdb}. \sys{} introduces \texttt{ResourceRuntime}, a governor that stores in the same process can share through the Rust, Python, or Node.js API. It enforces four limits:
\begin{itemize}
  \item \texttt{memory\_limit}: aggregate cap over all registered database instance quotas plus transient query and maintenance workspaces.
  \item \texttt{maintenance\_memory\_limit}: protected headroom reserved inside \texttt{memory\_limit} for flushes, compactions, snapshots, and shutdown checkpoints (defaulting to $\frac{1}{8}$ of any finite \texttt{memory\_limit} so foreground traffic cannot starve persistence). Foreground availability subtracts $\max(\text{reserved}, \text{active\_maint})$; maintenance may borrow idle foreground headroom while respecting the global cap.
  \item \texttt{max\_threads} ($\le 64$): upper bound on cached compute-pool worker threads shared across all attached databases.
  \item \texttt{max\_active\_tasks}: concurrency ceiling for foreground root operations, kept independent of maintenance root slots (capped at \texttt{max\_threads}) so shutdown drains are never deadlocked behind saturated queries.
\end{itemize}

\noindent\textbf{Four-phase draining shutdown.} Because Windows forbids deleting or moving memory-mapped files while any view remains open, relying on garbage-collected finalizers causes nondeterministic resource leaks. \sys{} implements a four-phase state machine,
\[
\texttt{open} \longrightarrow \texttt{draining} \longrightarrow \texttt{flushing} \longrightarrow \texttt{closed},
\]
with a retryable \texttt{failed} state if persistence errors occur. Calling \texttt{request\_shutdown()} immediately rejects new operations, halts periodic compaction, and prioritizes closing over routine maintenance once \texttt{active\_operations} reaches zero. Calling \texttt{close()} or \texttt{close\_timeout(d)} waits until pending reads drain, final checkpoints and WAL syncs complete, and all WAL writers, vector/payload \texttt{mmap} views, index handles, hooks, and file locks are released—guaranteeing immediate file movement, deletion, or reopening upon return, even if host-language wrapper objects remain alive.

\noindent\textbf{Binding concurrency boundary (PyO3 GIL).} While the Rust core releases locks per-instance and executes concurrent reads and writes across distinct stores in parallel under \texttt{ResourceRuntime}, the evaluated Python binding exhibits a host-runtime asymmetry: query calls (\texttt{search}, \texttt{search\_ids}, \texttt{tql}) and \texttt{close\_timeout} release the Python GIL, whereas synchronous \texttt{flush()} retains the GIL during file-group publication. Section~\ref{sec:eval:fleet} isolates this boundary by contrasting same-process Python, separate-process Python, and native same-process Rust under identical 50-store workloads.

\section{Experimental Evaluation}
\label{sec:eval}

We evaluate \sys{} across five dimensions: \textbf{Q1} online concurrency and hybrid pipelines against PostgreSQL~17+\texttt{pgvector}, DuckDB+VSS, and SQLite+\texttt{sqlite-vec} (Section~\ref{sec:eval:online}); \textbf{Q2} selectivity plan switching and Cascades skew stability (Section~\ref{sec:eval:plan}); \textbf{Q3} hard Linux \texttt{cgroup v2} RAM caps from 2,048 down to 256\,MiB (Section~\ref{sec:eval:cgroup}); \textbf{Q4} ext4 \texttt{SIGKILL} crash recovery, 50-agent resident density, and mixed R/W isolation across Python and Rust (Section~\ref{sec:eval:fleet}); and \textbf{Q5} agent memory retrieval ranking on LongMemEval-S (Section~\ref{sec:eval:memory}).

\subsection{Experimental Setup and Protocols}
\label{sec:eval:setup}

\noindent\textbf{Hardware and software.} All server-side benchmarks execute on a Tencent Cloud KVM virtual machine (AMD EPYC~9K85, 8~vCPUs across 4 physical cores, 15.1\,GiB RAM, swap disabled) running Linux~6.12 (Debian~13) on an ext4 filesystem (\texttt{/dev/vda3}). We evaluate \sys{} v0.9.5 (commit \texttt{686ec7f7}) against PostgreSQL~17.12 with \texttt{pgvector}~0.8.0 (HNSW $m{=}16, \text{ef\_construction}{=}128$, prepared statements, relational and JSONB schemas), DuckDB~2.0.1 with VSS (HNSW $M{=}16, \text{ef\_construction}{=}128$), and SQLite~3 with \texttt{sqlite-vec} (exact cosine scoring over a single vector column).

\noindent\textbf{Datasets and workloads.}
\begin{enumerate}
  \item \textbf{Cohere-100K (768d):} the first 100,000 corpus vectors and the separate query file from the Cohere Wikipedia benchmark~\cite{cohere1martifact} (disjoint validation \texttt{val=[0:256)} for calibration and test \texttt{eval=[256:556)} for evaluation), augmented with deterministic JSON attributes (category, active status, score, timestamp) and a directed labeled graph (5 \texttt{cites} edges + 1 \texttt{derived\_from} edge per node) defining five queries: \textbf{Q0} (Top-10 ANN), \textbf{Q1} (1\% bucket + \texttt{active} filter + exact vector rank), \textbf{Q2} (50\% bucket + \texttt{active} filter + Top-10 ANN), \textbf{Q3b} (1--3 outgoing \texttt{cites} hops, filter on \texttt{active}, then exact vector ranking over 91.5 candidates on average), and \textbf{Q4} (top-10 vector seeds $\rightarrow$ 1-hop \texttt{cites} expansion $\rightarrow$ \texttt{status=="active"} filter $\rightarrow$ exact vector rerank returning Top-10 \texttt{id} and \texttt{summary}, Fig.~\ref{fig:tql_q4}).
  \item \textbf{LongMemEval-S~\cite{wu2025longmemeval}:} Official per-question independent conversation histories encoded with \texttt{BAAI/bge-small-en-v1.5} (384d)~\cite{xiao2024cpack,bgeen15}, covering all 72 answerable knowledge-update (KU) questions plus a stratified control sample of 40 non-KU questions (8 per category across 5 non-KU types).
\end{enumerate}

\noindent\textbf{Measurement methodology.} Tunable ANN paths use search budgets selected on disjoint validation queries targeting 95\% Recall@10, and single-statement \tql{} uses the public defaults. We report the quality achieved on held-out queries. Request timing includes argument conversion and returned fields. \tql{} encodes float32 query components as round-trip-safe decimal literals. In the online matrix each path processes the same 300 held-out queries in the same shuffled order in each of five rounds. Each round starts with 16 validation requests. We test Q0 and Q4 at 1, 2, 4, and 8 closed-loop clients, and Q1, Q2, and Q3b at one client. An $n$-client run uses the same $n$ vCPUs across engines, assigning physical cores before SMT siblings. Throughput is the mean of the five round rates. P95 pools individual request times. Hard-memory benchmarks run inside isolated \texttt{systemd-run} \texttt{cgroup v2} scopes (\texttt{MemorySwapMax=0}, \texttt{IOAccounting=yes}, cold OS page cache per cell, 2,000-resample Bootstrap 95\% CIs over 250 steady queries after 50 cold queries). PostgreSQL runs inside the same cgroup (\texttt{pg\_in\_same\_cgroup=true}, \texttt{shared\_buffers} at 25\% of \texttt{MemoryMax}) with \texttt{EXPLAIN (ANALYZE, BUFFERS)} confirming \texttt{Index Scan} on every cell. All raw outputs are SHA-256 archived offline.

\subsection{Online Concurrency and Hybrid Query Performance}
\label{sec:eval:online}

\begin{figure*}[t]
  \centering
  \includegraphics[width=0.88\textwidth]{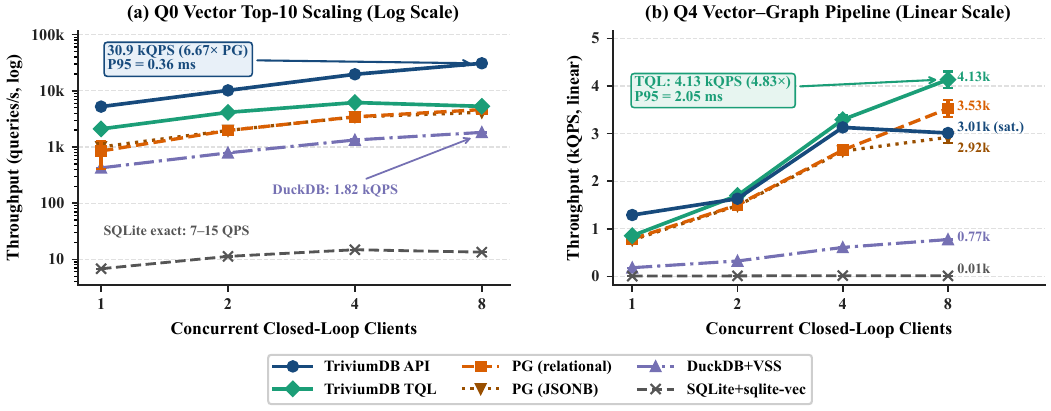}
  \caption{Closed-loop throughput on Cohere-100K under an identical query stream and CPU set across all six paths (five-round mean $\pm$ 1 SD): (a) Q0 Top-10 vector search on a log scale to keep exact SQLite visible alongside ANN paths; (b) Q4 vector--graph--filter--rerank pipeline on a linear kQPS scale exposing multi-call API saturation vs.\ single-statement \tql{} scaling.}
  \label{fig:online}
\end{figure*}

\begin{table*}[t]
\centering
\caption{Cohere-100K, five paired rounds of 300 queries per entry. Single-client latencies are P95 in ms. Parentheses give Recall@10 for Q0 and Q2 and top-10 oracle overlap for Q4. At eight clients we report QPS and P95 in ms.}
\label{tab:online_matrix}
\begin{tdbcheckedtable}{II}
\scriptsize\setlength{\tabcolsep}{3pt}
\begin{tabular}{@{}lrrrrrrr@{}}
\toprule
\textbf{System / path} & \textbf{Build (s)} & \textbf{Q0 (Rec.)} & \textbf{Q0 8-client QPS / P95} & \textbf{Q1} & \textbf{Q2 (Rec.)} & \textbf{Q3b} & \textbf{Q4 8-client QPS / P95 (ov.)} \\
\midrule
\sys{} API & 14.57 & 0.236 (95.00\%) & 30,863 / 0.361 & 20.381 & 0.575 (93.47\%) & 2.631 & 3,012 / 3.308 (93.43\%) \\
\sys{} \tql{} & 14.57 & 0.533 (92.50\%) & 5,292 / 1.687 & 7.916 & 318.06 (100.00\%) & 1.335 & 4,134 / 2.051 (90.67\%) \\
PG (relational) & 29.89 & 15.054 (94.87\%) & 4,628 / 2.401 & 3.999 & 1.557 (93.50\%) & 2.571 & 3,525 / 3.216 (93.23\%) \\
PG (JSONB) & 26.76 & 1.217 (94.60\%) & 4,137 / 2.619 & 2.885 & 1.483 (93.37\%) & 0.736 & 2,921 / 3.600 (92.80\%) \\
DuckDB+VSS & 18.93 & 2.726 (95.77\%) & 1,819 / 6.142 & 2.939 & 68.343 (100.00\%) & 6.129 & 775 / 14.395 (94.77\%) \\
SQLite+\texttt{sqlite-vec} & 3.64 & 149.86 (100.00\%) & 13 / 614.66 & 3.050 & 95.932 (100.00\%) & 4.461 & 13 / 610.88 (100.00\%) \\
\bottomrule\end{tabular}\end{tdbcheckedtable}\\[2pt]
\parbox{\textwidth}{\scriptsize Build time covers one completed build per physical layout on ext4, including the final flush or checkpoint. The two \sys{} paths share a store. Q1 and Q2 apply an \texttt{active} predicate in addition to the 1\% and 50\% bucket predicates. For relational PG at one client, round~1 incurred cold-page latency on Q0 (60.76\,ms), Q1 (26.26\,ms), and Q3b (3.55\,ms); pooled rounds 2--5 P95s were 1.212, 3.292, and 0.744\,ms, respectively. Q3b expands 1--3 outgoing \texttt{cites} hops before filtering (91.5 active candidates on average).}
\end{table*}

\noindent\textbf{Ingest and vector search (Q0).} The \sys{} store took 14.57\,s to build and flush on ext4. The relational PG build took 27.38\,s through loading, indexing and \texttt{ANALYZE}, followed by 2.51\,s for its checkpoint (\pairBuildPg{}\,s total). Both builds include the graph and attribute indexes. At eight clients, the \sys{} API delivered \textbf{\pairApiVecEightRate{}\,QPS} at \pairApiVecEightQual{}\% Recall@10, compared with \pairPgVecEightRate{}\,QPS at \pairPgVecEightQual{}\% for relational PG (Fig.~\ref{fig:online}a). The same 300 queries give single-client P95s of \pairDuckVecOneTail{}\,ms for DuckDB+VSS and \pairSqVecOneTail{}\,ms for exact SQLite. An exact scan through the \sys{} API took \pairExVecOneTail{}\,ms P95 with \pairExVecOneQual{}\% recall.

\noindent\textbf{Vector--graph pipelines (Q4).} With one client the \sys{} multi-call API handled \pairApiPipeOneRate{}\,QPS and single-statement \tql{} handled \pairTqlPipeOneRate{}\,QPS. The former crosses the Python/Rust boundary for seed search, edges, attributes, and reranking. The latter sends a vector literal and executes the pipeline under one read snapshot. At eight clients, \tql{} reached \textbf{\pairTqlPipeEightRate{}\,QPS} (\pairScale{}$\times$ its single-client rate) with \pairTqlPipeEightQual{}\% top-10 oracle overlap. The multi-call API delivered \pairApiPipeEightRate{}\,QPS at \pairApiPipeEightQual{}\% overlap, and relational PG delivered \pairPgPipeEightRate{}\,QPS at \pairPgPipeEightQual{}\%. Table~\ref{tab:online_matrix} gives eight-client results for every path, including DuckDB and SQLite.

\noindent\textbf{Filtered and graph-bounded search (Q1, Q2, Q3b).} On Q1, the narrow bucket and \texttt{active} predicates yielded P95s of \pairTqlNarrowOneTail{}\,ms for \tql{}, \pairPgNarrowOneTail{}\,ms for relational PG (\pairPgNarrowOneWarmTail{}\,ms in rounds 2--5; \pairJsonNarrowOneTail{}\,ms JSONB), and \pairSqNarrowOneTail{}\,ms for SQLite. On Q3b, \tql{} took \pairTqlGraphOneTail{}\,ms, whereas PG took \pairJsonGraphOneTail{}\,ms on JSONB and \pairPgGraphOneTail{}\,ms pooled across all five rounds on the relational schema (\pairPgGraphOneWarmTail{}\,ms in rounds 2--5 after round-1 cold pages). On broad-filter Q2, the \sys{} API reached \pairApiBroadOneQual{}\% Recall@10 at \pairApiBroadOneTail{}\,ms P95 and relational PG reached \pairPgBroadOneQual{}\% at \pairPgBroadOneTail{}\,ms. Single-statement \tql{} used Property-First for this broad filter, returning \pairTqlBroadOneQual{}\% at \pairTqlBroadOneTail{}\,ms. DuckDB returned \pairDuckBroadOneQual{}\% at \pairDuckBroadOneTail{}\,ms on the same queries.

\subsection{Cross-Modal Plan Switching and Skew Stability}
\label{sec:eval:plan}

\begin{figure*}[t]
  \centering
  \includegraphics[width=0.85\textwidth]{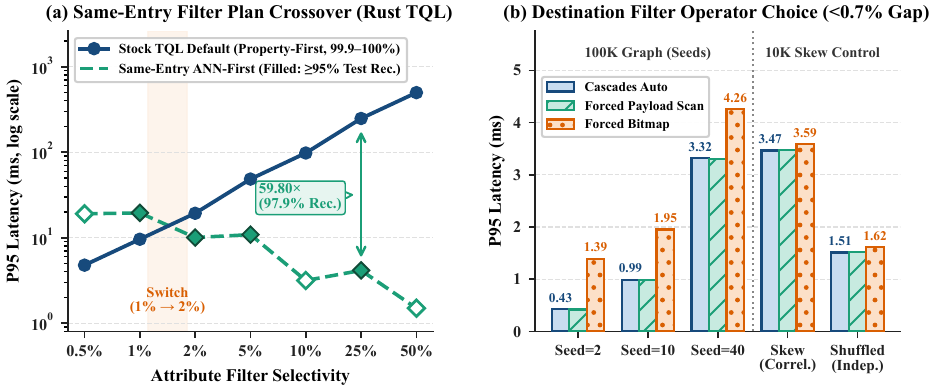}
  \caption{Same-entry Rust \tql{} physical-plan evaluation: (a) selectivity sweep from 0.5\% to 50\% on Cohere-100K comparing default Property-First against same-entry ANN-First calibrated on $\{128, 512, 2048, 4096\}$ (filled diamonds meet $\ge 95\%$ recall on both validation and held-out test splits; hollow diamonds fall below 95\% on test); (b) Cascades automatic destination-filter selection after \texttt{EXPAND} across seed counts and correlated 10K out-degree skew, within $<0.7\%$ of the best forced operator.}
  \label{fig:plan}
\end{figure*}

To measure the cost model of Section~\ref{sec:execution:crossover} without binding overhead, we instrument a same-entry Rust \tql{} harness verified for exact Top-10 equivalence (20/20 queries) against the unmodified \tql{} engine.

\noindent\textbf{Selectivity switch in \texttt{SEARCH VECTOR ... WHERE}.} Fig.~\ref{fig:plan}(a) sweeps attribute selectivity from 0.5\% to 50\% on Cohere-100K, calibrating ANN-First candidate width on 48 validation queries from $\{128, 512, 2048, 4096\}$ and testing on 80 held-out queries. The default Property-First path shows linear P95 growth from 4.773\,ms (0.5\%) and 9.595\,ms (1\%) to 19.298\,ms (2\%), 48.481\,ms (5\%), 97.80\,ms (10\%), 247.88\,ms (25\%), and 497.16\,ms (50\%), parsing 16.4\,MB of payloads across 25,000 candidates per query at 25\%. On this workload, Property-First is faster at 0.5\% and 1\% selectivity (4.77/9.60\,ms vs.\ 19.02/19.50\,ms), whereas ANN-First becomes faster at 2\%. At the three selectivities where both paths reach the 95\% recall target on validation and test splits—2\% (97.63\% Rec., $B{=}2048$), 5\% (98.88\% Rec., $B{=}2048$), and 25\% (97.88\% Rec., $B{=}512$)—same-entry ANN-First lowers P95 latency by \textbf{1.92$\times$}, \textbf{4.47$\times$}, and \textbf{59.80$\times$} (4.145\,ms vs.\ 247.88\,ms at 25\%, 95\% CI $[59.03, 60.56]$). At 10\% ($B{=}512$) and 50\% ($B{=}128$), validation-calibrated ANN-First ran in 3.159\,ms and 1.497\,ms but measured 94.63\% and 93.38\% on held-out queries; both are plotted as hollow markers and excluded from qualifying speedups.

\noindent\textbf{Cascades destination-filter choice under skew.} Fig.~\ref{fig:plan}(b) evaluates Cascades' production operator choice for post-expansion destination filtering (\texttt{EXPAND [:cites*1..1] ... WHERE}) across seed counts $g \in \{2, 10, 40\}$ on 100K nodes and a 10K control graph correlating source-matched seeds with high out-degree hubs (out-degree 32 vs.\ 4.04 shuffled). Across all five cases, Cascades selects \texttt{PayloadFilterScan} over \texttt{PropertyBitmapLookup} intersection, staying within \textbf{$<0.7\%$} of the best forced operator (0.426, 0.989, and 3.320\,ms vs.\ 1.392, 1.954, and 4.257\,ms for forced bitmap intersection on $g{=}2/10/40$). Even when correlated out-degree caused Cascades to underestimate expanded cardinality by $8.4\times$ (estimated 38 vs.\ actual 320 nodes), its operator choice remained optimal (3.467\,ms auto vs.\ 3.471\,ms forced scan vs.\ 3.587\,ms forced bitmap) because scanning small expanded frontiers stays cheaper than intersecting corpus-wide bitmaps.

\subsection{Hard Container Memory Budgets (\texttt{cgroup v2})}
\label{sec:eval:cgroup}

\begin{figure*}[t]
  \centering
  \includegraphics[width=0.85\textwidth]{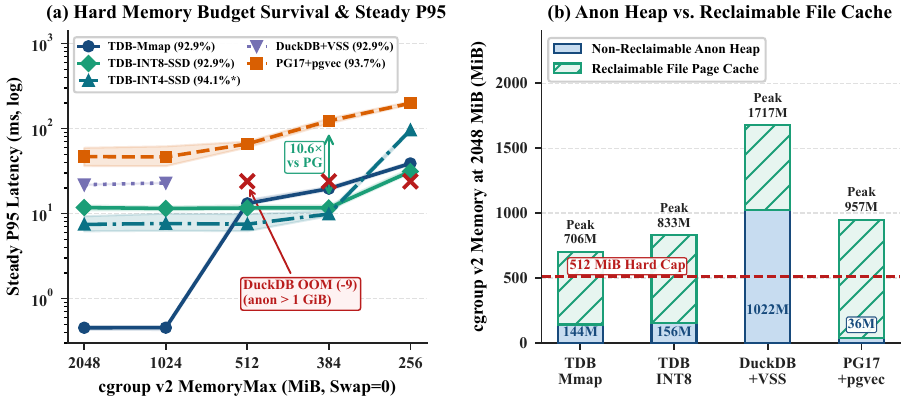}
  \caption{Hard Linux \texttt{cgroup v2} memory-budget evaluation on Cohere-100K (zero swap, cold page cache per cell, PostgreSQL server inside the same cgroup): (a) steady-state 250-query P95 latency with 95\% Bootstrap CIs (2,000 resamples) from 2,048 down to 256\,MiB; (b) 2,048\,MiB non-reclaimable anonymous heap vs.\ reclaimable file page cache explaining why DuckDB+VSS OOMs at $\le 512$\,MiB while \sys{} degrades smoothly.}
  \label{fig:cgroup}
\end{figure*}

\begin{table*}[t]
\centering
\caption{Hard Linux \texttt{cgroup v2} memory matrix (zero swap, Cohere-100K 768d, 300 queries = 50 cold + 250 steady). Steady P95 in ms; PG~17 runs inside the same cgroup with \texttt{EXPLAIN (ANALYZE, BUFFERS)} verifying \texttt{Index Scan} on all 5 cells.}
\label{tab:cgroup_matrix}
\begin{tdbcheckedtable}{III}
\scriptsize
\setlength{\tabcolsep}{2.4pt}
\begin{tabular}{@{}lrrrrrrrrrr@{}}
\toprule
\textbf{Engine / Mode} & \textbf{Rec.} & \textbf{2048M} & \textbf{1024M} & \textbf{512M} & \textbf{384M} & \textbf{256M} & \textbf{Anon (2G)} & \textbf{Open / TTFQ} & \textbf{384M I/O} & \textbf{384M Flt / Hit:Rd} \\
\midrule
\sys{}-Mmap & 92.9\% & \textbf{0.454} & \textbf{0.455} & 13.18 & 19.67 & 38.93 & 143.5\,M & 1.69\,s / \textbf{0.87\,ms} & \textbf{812.4\,M}$^\S$ & 16,799 majflt \\
\sys{}-INT8-SSD & 92.9\% & 11.77 & 11.50 & 11.65 & 11.65 & \textbf{31.29} & 156.5\,M & 1.87\,s / 16.5\,ms & 863.1\,M & \textbf{8 majflt} \\
\sys{}-INT4-SSD$^*$ & 94.1\%$^*$ & 7.46 & 7.65 & \textbf{7.51} & \textbf{9.89} & 96.16 & 163.1\,M & 1.85\,s / 63.4\,ms & 896.2\,M$^\S$ & 8 (40.7K @256M) \\
DuckDB+VSS & 92.9\% & 21.86 & 22.96 & \textbf{OOM} & \textbf{OOM} & \textbf{OOM} & 1,022.2\,M & 0.14\,s / 1,601\,ms & \missing & SIGKILL (-9) \\
PG~17+\texttt{pgvec} & 93.7\% & 46.81 & 46.39 & 66.05 & 123.29 & 199.02 & \textbf{36.2\,M} & \textbf{0.06\,s} / 344\,ms & 1,483.6\,M & 554:668 (384M) \\
\bottomrule
\end{tabular}
\end{tdbcheckedtable}
\\[2pt]
\parbox{\textwidth}{\scriptsize $^*$\texttt{TDB-INT4-SSD} requires $4\times$ wider rerank pool (\texttt{rk=512, rl=256}; val recall 94.69\% $<$ 95\% target) and incurs 3,250.2\,MiB read I/O at 256\,MiB. $^\S$\texttt{cgroup\_io\_read\_mb} spans cold open + 300 queries; PG~17 buffer hit:read shifts from 1,196:26 (2048M) $\rightarrow$ 1,026:196 (1024M) $\rightarrow$ 657:565 (512M) $\rightarrow$ 554:668 (384M) $\rightarrow$ 361:861 (256M).}
\end{table*}

Fig.~\ref{fig:cgroup} and Table~\ref{tab:cgroup_matrix} evaluate survival and steady-state latency as hard container RAM shrinks from 2,048\,MiB down to 256\,MiB (below the 307\,MiB raw FP32 vector array).

\noindent\textbf{Anonymous heap cliff vs.\ reclaimable page cache.} At 2,048\,MiB, DuckDB+VSS allocates \textbf{1,022.2\,MiB} of non-reclaimable anonymous heap (peak 1,716.7\,MiB) for its in-memory HNSW structure and is \textbf{OOM-killed (\texttt{SIGKILL}, exit $-9$)} at 512, 384, and 256\,MiB (Fig.~\ref{fig:cgroup}(b)). In contrast, \sys{}'s SM-L2 routing graph and metadata hold only \textbf{143.5--156.5\,MiB} of anonymous RAM while vectors remain in reclaimable file pages or compact \texttt{centered\_int8} rows.

\noindent\textbf{Flat SSD rerank latency vs.\ page-fault thrashing.} When RAM fits the 307\,MiB \texttt{.vec} file (2,048 and 1,024\,MiB), \texttt{TDB-Mmap} sustains \textbf{0.454--0.455\,ms} steady P95 ($48\times$ faster than DuckDB, $103\times$ faster than cold-started PG~17). At 512 and 384\,MiB, \texttt{TDB-Mmap} incurs 10,947 and 16,799 major page faults, rising to 13.18\,ms and 19.67\,ms. Enabling \texttt{TDB-INT8-SSD} removes this cliff: $3.7\times$-compressed Direct-I/O rows paired with hot SM-L2 routing keep steady P95 flat at \textbf{11.50--11.77\,ms} down to \textbf{384\,MiB} with only \textbf{7--8 major faults}—delivering \textbf{10.58$\times$ lower P95 latency than PostgreSQL~17} (123.29\,ms) at 384\,MiB and \textbf{6.36$\times$ lower P95} at 256\,MiB (31.29\,ms vs.\ 199.02\,ms) at zero recall loss vs.\ FP32 Mmap (92.87\%). PostgreSQL's \texttt{EXPLAIN (ANALYZE, BUFFERS)} telemetry confirms the cause: even on \texttt{Index Scan(idx\_pg\_e3\_vec)}, HNSW page traversal shifts from 1,196 hits / 26 reads (2,048\,MiB, 461.6\,MiB I/O) to 554 hits / 668 reads (384\,MiB, 1,483.6\,MiB I/O) and 361 hits / 861 reads (256\,MiB, 1,838.4\,MiB I/O).

\noindent\textbf{Low-RAM operating trade-offs.} First, \texttt{TDB-INT4-SSD} reaches 7.46--9.89\,ms down to 384\,MiB, but 4-bit quantization forces a $4\times$ wider rerank pool (\texttt{recall\_k=512, rerank\_limit=256}, validation recall 94.69\%); at 256\,MiB, reading 256 cold rows per query drives 3,250.2\,MiB of disk reads and spikes P95 to 96.16\,ms, making \texttt{centered\_int8} the predictable low-RAM preset. Second, upfront CRC verification and SM-L2 loading give \sys{} 1.69--2.53\,s cold open time but near-instant first-query latency (\texttt{cold\_ttfq} \textbf{0.87\,ms} Mmap at 2,048\,MiB, 16.5\,ms INT8-SSD), whereas DuckDB and PostgreSQL open in 0.14\,s and 0.06\,s but pay \textbf{1,601\,ms} and \textbf{344\,ms} on the first query.

\subsection{Crash Recovery, Multi-Agent Density, and Isolation}
\label{sec:eval:fleet}

\begin{figure*}[t]
  \centering
  \includegraphics[width=0.85\textwidth]{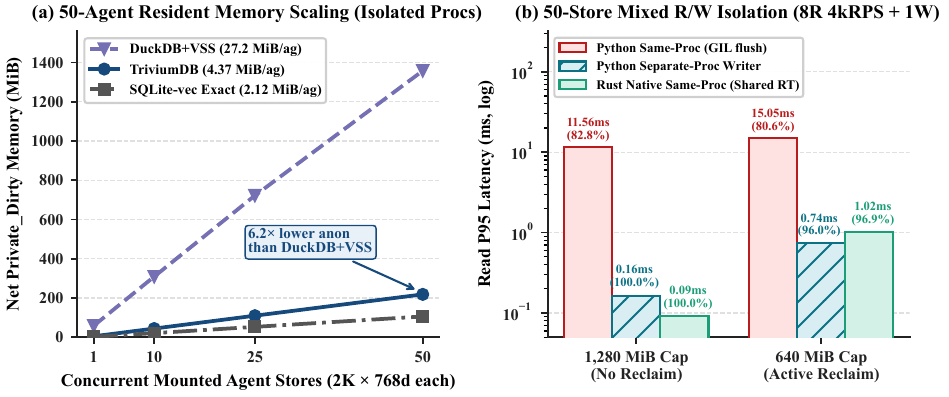}
  \caption{Multi-agent density and mixed R/W isolation: (a) isolated-process net \texttt{Private\_Dirty} memory scaling from 1 to 50 co-located agent stores ($2\text{K}\times 768\text{d}$ each), where \sys{} uses $6.2\times$ less private RAM than DuckDB+VSS; (b) 50-store active mixed workload (8 readers at 4,000\,RPS + 1 writer at 16\,upd/s, flush/4) comparing same-process Python, separate-process Python writer, and native same-process Rust.}
  \label{fig:fleet}
\end{figure*}

\begin{table*}[t]
\centering
\caption{ext4 writer-\texttt{SIGKILL} crash verification (360 trials) and 50-store mixed R/W isolation (8 readers $\times$ 500\,RPS = 4,000\,RPS + 50th-store writer 16\,upd/s, flush/4).}
\label{tab:crash_fleet}
\begin{tdbcheckedtable}{IV}
\scriptsize
\setlength{\tabcolsep}{2.4pt}
\begin{tabular}{@{}lrrrr|lrrrr@{}}
\toprule
\multicolumn{5}{@{}c|}{\textbf{(a) ext4 Writer-\texttt{SIGKILL} Injection (360 Trials)}} & \multicolumn{5}{c@{}}{\textbf{(b) 50-Store Mixed R/W Isolation (20\,ms SLO)}} \\
\textbf{Engine} & \textbf{Rand.} & \textbf{Bdry.} & \textbf{Lost} & \textbf{Open+Chk} & \textbf{Stack (Cap)} & \textbf{RO P95} & \textbf{RW P95} & \textbf{RW $\le$20ms} & \textbf{Isolation Regime} \\
\midrule
\sys{} 1-Tx & \textbf{0/100} & \textbf{0/20} & \textbf{0/120} & 2.47\,ms & Py Same (1280M)$^\ddagger$ & 0.151 & 11.560 & 82.85\% & PyO3 \texttt{flush()} GIL \\
SQLite 1-DB & \textbf{0/100} & \textbf{0/20} & \textbf{0/120} & \textbf{0.95\,ms} & Py Sep. (1280M)$^\ddagger$ & \missing & 0.164 & \textbf{100.00\%} & Writer isolated \\
SQLite 2-DB & 44/100 & 20/20 & 0/120 & 0.93\,ms & \textbf{Rust Same (1280M)} & \textbf{0.080} & \textbf{0.092} & \textbf{100.00\%} & GIL-free core \\
\cmidrule(lr){1-5}
\multicolumn{5}{@{}l|}{\scriptsize 50-Agent Net \texttt{Private\_Dirty} (isolated procs):} & Py Same (640M) & 0.395 & 15.051 & 80.61\% & GIL + reclaim \\
\multicolumn{5}{@{}l|}{\scriptsize TDB \textbf{4.37} vs.\ DuckDB 27.16 ($6.2\times$) vs.\ SQLite 2.12\,MiB/ag} & Py Sep. (640M)$^\dagger$ & \missing & 0.692--0.736 & 96.02--96.39\% & Reclaim + I/O \\
\multicolumn{5}{@{}l|}{\scriptsize (Warm P95: TDB 0.191 vs.\ DuckDB 4.21, SQLite 2.33\,ms)} & \textbf{Rust Same (640M)} & \textbf{0.096} & \textbf{1.020} & \textbf{96.88\%} & Pure kernel floor \\
\bottomrule
\end{tabular}
\end{tdbcheckedtable}
\\[2pt]
\parbox{\textwidth}{\scriptsize $^\ddagger$Controlled Python pair at 1,280\,MiB uses identical per-store independent runtimes (shared-RT Py Same: 11.612\,ms, 82.88\%). $^\dagger$At 640\,MiB the 49 reader stores used per-store runtimes (0.692\,ms, 96.39\%) or one shared runtime (0.736\,ms, 96.02\%). The writer had its own runtime in the same cgroup. Reader service P95 0.144--0.154\,ms; 412 \texttt{memory.events.max}, 0 OOM. Rust 640M RW service P95 = 0.408\,ms; recall 98.63--98.64\%.}
\end{table*}

\noindent\textbf{ext4 writer-\texttt{SIGKILL} crash recovery.} Table~\ref{tab:crash_fleet}(a) injects 360 abrupt writer-process \texttt{SIGKILL} faults on ext4 (100 random mid-stream kills plus 20 deterministic boundary kills—placed immediately before \texttt{commit()} for single-transaction engines and between DB1 and DB2 commits for split SQLite) while updating vector, payload, and edge versions synchronously. Both \sys{} single-transaction persistence and single-database SQLite record \textbf{0/100 random torn states, 0/20 boundary torn states, and 0/120 lost acknowledgments} (reopen+verify P95 2.47\,ms vs.\ 0.95\,ms for SQLite). Splitting vector/document and graph state across two uncoordinated SQLite databases suffers \textbf{44/100 random} and \textbf{20/20 boundary torn recoveries} in unacknowledged transactions. This test verifies fail-stop writer termination under ext4 syncs; it does not inject step-by-step faults across the four checkpoint stages or simulate host power loss or block-device write reordering.

\noindent\textbf{50-agent resident density.} Fig.~\ref{fig:fleet}(a) measures isolated-process net incremental \texttt{Private\_Dirty} memory across 1, 10, 25, and 50 mounted agent stores ($2\text{K}\times 768\text{d}$ each). \sys{} scales linearly at \textbf{4.37\,MiB/agent} (218.6\,MiB at 50 agents, warm P95 0.191\,ms, close P95 0.81\,ms)—\textbf{6.2$\times$ lower} than DuckDB+VSS (27.16\,MiB/agent, 1,358.2\,MiB total, warm P95 4.21\,ms). Exact SQLite+\texttt{sqlite-vec} uses 2.12\,MiB/agent because it holds no ANN graph, at $12.2\times$ slower warm queries (2.33\,ms) and $220\times$ slower cold first queries (50.62\,ms vs.\ 0.23\,ms).

\noindent\textbf{50-store mixed R/W isolation across Python and Rust.} Fig.~\ref{fig:fleet}(b) and Table~\ref{tab:crash_fleet}(b) subject 50 co-located stores to 8 readers firing 4,000\,RPS (20\,ms SLO) while a writer updates the 50th store at 16\,upd/s with \texttt{flush()} every 4 commits under 1,280\,MiB (no reclaim) and 640\,MiB (active cgroup reclaim, 0 OOM):
\begin{enumerate}
  \item \emph{Controlled Python isolation pair (1,280\,MiB):} Holding the Python runtime, per-store independent runtimes, and ext4 disk constant and moving only the 50th-store writer to a separate process restores 20\,ms SLO adherence from \textbf{82.85\%} (49,709/60,000, P95 \textbf{11.560\,ms}; shared RT 82.88\%, 11.612\,ms) to \textbf{100.00\%} (60,000/60,000, P95 \textbf{0.164\,ms}). Because 97--98\% of same-process misses overlap \texttt{flush()} intervals (which span only 24--25\% of requests), this pair isolates synchronous PyO3 \texttt{flush()} GIL retention as the deployment bottleneck and gives Python operators a direct process-isolation mitigation.
  \item \emph{640\,MiB active reclaim in Python:} Under 412 \texttt{memory.events.max} reclaim events (0 OOM), same-process Python drops to 80.61\% (P95 15.051\,ms). With a separate writer, \textbf{96.39\%} of scheduled reads met the deadline when each reader store had its own runtime (P95 0.692\,ms), and \textbf{96.02\%} when all 49 reader stores shared one \texttt{ResourceRuntime} (P95 0.736\,ms). In both cases the writer used its own runtime, and the two processes shared the 640\,MiB cgroup cap.
  \item \emph{Native same-process Rust (shared \texttt{ResourceRuntime}, 240K reads):} Running the complete 50-store workload natively in Rust removes the Python runtime and GIL entirely: at 1,280\,MiB, read-write P95 is \textbf{0.0919\,ms} (+11.5\,$\mu$s over read-only 0.0804\,ms, \textbf{100.00\%} SLO); at 640\,MiB, native Rust attains 99.28\% RO (P95 0.096\,ms) and \textbf{96.88\% RW} (P95 1.020\,ms, service P95 0.408\,ms), isolating the $\approx 2.4$\,pp cost of Linux page-cache reclaim and synchronous disk I/O under tight container limits.
\end{enumerate}

\subsection{Agent Memory Study on LongMemEval-S}
\label{sec:eval:memory}

We evaluate retrieval ordering on official per-question \texttt{LongMemEval-S} histories (72 answerable knowledge-update queries + 40 stratified non-update controls) inside \sys{} using \texttt{BAAI/bge-small-en-v1.5} (384d) embeddings and BM25 lexical scoring. Each conversation turn is stored as a node; heuristic supersession relations linking updated facts to earlier turns are stored as typed edges in the same store.

Over the same 20 hybrid seeds, we compare four ranking strategies returning Top-10 memory blocks: (i) base hybrid vector+BM25 (\texttt{M4}), (ii) no-graph near-tie temporal sorting ($\Delta \le 0.04$), (iii) supersession-edge reranking restricted to existing seeds, and (iv) supersession-edge reranking with out-of-seed graph expansion (\texttt{M5c}). On the 72 answerable KU queries, ranking the latest ground-truth session ahead of superseded sessions improves from \textbf{50/72 (69.44\%)} (\texttt{M4}) to \textbf{62/72 (86.11\%)} (near-tie time) and \textbf{65/72 (90.28\%)} for both seed-only and expanded edge paths (15W--0L vs.\ \texttt{M4}, two-sided exact binomial test on the discordant pairs (McNemar design~\cite{mcnemar1947note}) $p = 6.1 \times 10^{-5}$; +3/72 vs.\ time, $p = 0.375$).

On the stricter turn-level evidence-block ordering metric ($n{=}70$ questions with turn annotations on both sides), the four strategies score \textbf{44/70} (\texttt{M4}) $\rightarrow$ \textbf{55/70} (near-tie time) $\rightarrow$ \textbf{59/70} (seed-only edge reranking) $\rightarrow$ \textbf{59/70} (edge reranking + expansion) (15W--0L vs.\ \texttt{M4}, $p = 6.1\times 10^{-5}$; +4/70 or +5.71\,pp vs.\ time, 6W--2L, exact McNemar $p = 0.289$). Because seed-only edge reranking matches full expansion item-for-item (\textbf{59/70} vs.\ \textbf{59/70}), the visible ordering gain on this subset comes primarily from promoting already-retrieved newer evidence ahead of stale turns, while graph expansion substitutes 87 out-of-seed nodes across 48/72 queries without changing the strict-order count. Across the 40 stratified non-update control queries (single-session user/assistant/preference, multi-session, temporal reasoning), all four methods produced identical results on the measured retrieval metrics (\textbf{38/40} full-evidence hit, \textbf{96.25\%} mean session recall) with no observed degradation.

\section{Related Work and Engineering Boundaries}
\label{sec:related}

\subsection{Related Work}
\label{sec:related:lit}

\noindent\textbf{Agent memory.} Li et al.~\cite{li2026agentdata} distinguish memory operators from their storage substrates. MemGPT pages conversation context between memory tiers~\cite{packer2023memgpt}. Mem0 extracts and consolidates salient facts, with a graph variant for relations~\cite{chhikara2025mem0}. Zep tracks changing facts in a temporal knowledge graph~\cite{rasmussen2025zep}, while A-Mem links notes and updates their descriptions as new memories arrive~\cite{xu2025amem}. HippoRAG ranks evidence with personalized PageRank~\cite{gutierrez2024hipporag}. GraphRAG answers corpus-wide questions using community summaries~\cite{edge2024graphrag}. AkasicMEM runs on a unified vector--graph--relational backend and tracks authorization across derived memories~\cite{bae2026akasic}. Our unit of study is the embedded store that commits a memory update, retrieves its evidence, and shares a host memory budget with other stores.

\noindent\textbf{Embedded and hybrid query engines.} SQLite supports exact vector scoring through \texttt{sqlite-vec}~\cite{hipp2020sqlite,garcia2024sqlitevec}. DuckDB adds HNSW through VSS~\cite{raasveldt2019duckdb,duckvss}, and PostgreSQL exposes vector operators through \texttt{pgvector}~\cite{stonebraker1986postgres,kane2024pgvector}. NaviX integrates vector search into K\`{u}zu~\cite{feng2023kuzu,sehgal2025navix}. It stores HNSW on disk and passes the qualifying node set from a graph subquery to vector search. \sys{} uses two-bit routing and optional compressed SSD reranking. In our hybrid workload, a query retrieves vector seeds first, then expands labeled edges, filters nodes, and fetches documents under one read snapshot.

\noindent\textbf{Vector search and resource management.} Milvus provides a vector DBMS~\cite{wang2021milvus}. AnalyticDB-V combines vector and structured predicates~\cite{wei2020analyticdbv}, while VBASE interleaves relational operators with similarity search via relaxed monotonicity~\cite{zhang2023vbase}. Filtered-DiskANN and ACORN incorporate predicates into graph search~\cite{gollapudi2023filtereddiskann,patel2024acorn}. DiskANN traverses an SSD-resident graph~\cite{jayaram2019diskann}, SPANN keeps cluster centroids in memory and posting lists on disk~\cite{chen2021spann}, and SPFresh supports incremental updates to a partitioned index~\cite{xu2023spfresh}. RaBitQ bounds distance-estimation error with compact codes~\cite{gao2024rabitq}. \sys{} builds on \quiver{}'s two-bit graph construction and navigation~\cite{xiao2026quiver}. RocksDB already coordinates caches and background work across instances~\cite{dong2021rocksdb}. Here the shared budget covers hybrid query workspaces and reserves memory for checkpoint publication across agent stores.

\subsection{Threats to Validity and Engineering Boundaries}
\label{sec:related:limits}

Five concrete boundaries scope our current implementation and evaluation:
\begin{enumerate}
  \item \textbf{Scale.} Experiments cover 100K$\times$768d vectors (plus 50$\times$2K fleets). The separate \quiver{} index evaluation covers 1M--5M vectors~\cite{xiao2026quiver}. Here the graph adjacency remains resident as the store grows.
  \item \textbf{Filter shorthand and narrow predicates.} The single-clause \texttt{SEARCH VECTOR ... WHERE} shorthand currently executes Property-First only, leaving Section~\ref{sec:eval:plan}'s $1.92\times\text{--}59.80\times$ ANN-First speedup as a planned shorthand integration; on 1\% narrow filters (Q1), inline relational B-trees still outpace JSON payload rechecks.
  \item \textbf{PyO3 \texttt{flush()} GIL.} Synchronous Python \texttt{flush()} currently retains the GIL. Under the 1,280\,MiB cap, isolating the writer let all scheduled reads finish within 20\,ms (Table~\ref{tab:crash_fleet}(b)).
  \item \textbf{Crash and startup scope.} ext4 crash tests cover abrupt writer-process \texttt{SIGKILL} rather than host power loss or step-by-step checkpoint injection. Upfront CRC/SM-L2 loading yields 0.87\,ms first queries at 1.69--2.53\,s cold open on 100K stores, favoring long-lived agents over ephemeral functions.
  \item \textbf{Retrieval-only LongMemEval-S.} Section~\ref{sec:eval:memory} measures retrieval order. On the 70 questions with turn-level evidence annotations, supersession-edge reranking orders 59 correctly, compared with 44 for vector+BM25 ($p = 6.1\times 10^{-5}$) and 55 for near-tie recency ($p = 0.289$).
\end{enumerate}

\section{Conclusion}
\label{sec:conclusion}

We presented \sys{}, a resource-bounded embedded Rust storage engine unifying dense vectors, labeled named graphs, sparse text, and JSON documents under a single \nodeid{} namespace, a shared WAL, and a 64\,KiB-aligned \texttt{.idx} container. Two decoupled storage mechanisms address distinct agentic systems requirements: shared-WAL transactions with atomic file-group publication eliminate cross-modal torn crash states under writer \texttt{SIGKILL}, while separating compact \quiver{} SM-L2 routing from \texttt{madvise}-reclaimable cold vectors and centered-INT8 SSD reranking bounds anonymous RAM and sustains low-memory query latency across co-located stores governed by \texttt{ResourceRuntime}.

Evaluations on Cohere-100K and LongMemEval-S demonstrate \pairApiVecEightK{}\,kQPS concurrent vector search ($\pairVecAdv{}\times$ relational PostgreSQL~17), $\pairScale{}\times$ single-\tql{} hybrid scaling, 0/120 torn states across ext4 \texttt{SIGKILL} trials, 11.65\,ms vs.\ 123.29\,ms P95 latency against PostgreSQL at 384\,MiB RAM where DuckDB+VSS OOMs, and 4.37 vs.\ 27.16\,MiB/agent private RAM across 50 stores. Under mixed reads and writes at 1,280\,MiB, all scheduled reads finished within 20\,ms in both writer-isolated Python and native Rust. At 640\,MiB, native Rust met the same deadline on 96.88\% of reads. Future work targets three directions: unifying cost-based ANN-First routing and binary vector binding into \tql{}'s filter shorthand, releasing the Python GIL inside PyO3 \texttt{flush()}, and paging navigation adjacency from SSD for multi-million-node agents.

\bibliographystyle{IEEEtran}
\bibliography{references}

\vskip -2\baselineskip plus -1fil
\begin{IEEEbiographynophoto}{Wenxuan Xiao}
is with Astrmira Tech. and is the creator of \sys{}. His research focuses on embedded multimodal storage engines, ANN indexing, and resource-bounded database systems for AI agents.
\end{IEEEbiographynophoto}
\vskip -2.2\baselineskip plus -1fil
\begin{IEEEbiographynophoto}{Xu Cao}
is with Astrmira Tech. His research interests include vector indexing, hyperbolic retrieval, and systems infrastructure for agentic AI.
\end{IEEEbiographynophoto}

\vskip -2.2\baselineskip plus -1fil
\begin{IEEEbiographynophoto}{Chengcheng Li}
is a C++ and Rust engineer with Astrmira Tech. and an author of open-source software. His experience includes deploying database systems and designing tests for them.
\end{IEEEbiographynophoto}

\end{document}